\documentclass[sigconf]{acmart}
\usepackage{popets}

\usepackage{xspace}
\usepackage{xurl}
\usepackage{tikz}
\usetikzlibrary{arrows.meta,positioning,calc}

\setcopyright{popets}
\copyrightyear{2027}

\acmISBN{}
\acmConference[arXiv]{arXiv preprint}
\providecommand{\sys}{\textsc{PQP2P}\xspace}
\newcommand{\msg}[1]{\textsf{#1}}
\newcommand{\Hf}{\mathsf{H}}
\newcommand{\Ext}{\mathsf{Extract}}
\newcommand{\Exp}{\mathsf{Expand}}
\newcommand{\lbl}[1]{\text{``#1''}}
\newcommand{\cat}{\,\|\,}

\begin{document}

\title[Removing the Last Trusted Server]{Removing the Last Trusted Server: Self-Hosted VPNs with Live Post-Quantum Rekeying Through NATs}

\author{Manuel Herrador - mherrador@ujaen.es}
\affiliation{%
  \institution{University of Jaen, Department of Computer Science}
  \country{Spain}}

\renewcommand{\shortauthors}{Manuel Herrador}

\begin{abstract}
VPNs are among the most widely used privacy tools, yet they move trust rather
than remove it: a commercial provider sees its customers' destinations and
identity, and mesh VPNs depend on a coordination server that registers every
device, distributes its keys and learns its addresses and online times.
Providers now add post-quantum key exchange against ``harvest now, decrypt
later'', but the trust model stays. We present \sys, a personal VPN between a
user's own devices that needs no account, provider or coordination server.
Two devices pair once through a 558-byte encrypted file on any untrusted web
space, or a pasted code; the pairing transcript yields the first pre-shared
key. The devices then traverse NATs on one UDP port, fall back to the user's
own relay only when no direct path exists, and run unmodified WireGuard whose
pre-shared key is replaced every two minutes by a hybrid ML-KEM-768/X25519
exchange in the tunnel's own socket, so the post-quantum exchange follows
hole-punched and relayed paths alike. The tunnel starts only after the first
exchange and fails closed when the key stops refreshing. A commit--reveal
safety number bounds a man-in-the-middle's success to $10^{-6}$, opt-in
remembered devices reconnect without codes, and the user's own server can be
the exit, with IPv6 and (except on macOS) DNS leak protection. We evaluate
\sys in a NAT
laboratory, on six platforms and on real devices and networks, measure its
costs (0.5\,ms of CPU and 2.6\,kB per rekeying), and report a NAT failure mode
in which the order of the first probes decides whether a direct path exists.
\end{abstract}

\keywords{post-quantum cryptography, virtual private networks, WireGuard, NAT traversal, metadata privacy, self-hosting}

\maketitle

\section{Introduction}
\label{sec:intro}

Virtual private networks (VPNs) are among the most widely used
privacy-enhancing technologies. People use them to protect their traffic on
untrusted local networks, to reach their own devices at home, and to keep
their browsing from their Internet service provider~\cite{dutkowska2022vpn,
namara2020vpn}. A VPN does not remove trust, however; it moves it. A
commercial VPN provider observes the destinations, timing and volume of its
customers' traffic together with their payment identity, and measurement
studies have repeatedly found clients and providers that leak or misuse that
position~\cite{perta2015glance, ikram2016android, khan2018vpn,
ramesh2022vpnalyzer}. Mesh VPNs, which connect a user's own devices
directly, replace the provider by a coordination server that registers every
device, distributes its public keys, and learns its current network addresses
and when it is online~\cite{tailscale2020works, netbirdha}. Such a server holds
the user's device graph and a coarse location history---metadata that is
often as revealing as content~\cite{mayer2016metadata}---and, unless an
optional signing layer is enabled~\cite{tailnetlock}, it can introduce keys of
its own choosing.

\paragraph{Relevance to real-world privacy}
This paper is about the people who want what a VPN promises for their own
devices---reaching a home computer from a phone, or browsing through a server
they rent---without handing a company the list of their devices, their
addresses and their online times, and without leaving their recorded traffic
to future quantum computers. We show that this is possible with today's
networks, operating systems and standard cryptography, and we measure where
it still fails.

A second, slower threat concerns content. WireGuard~\cite{donenfeld2017wireguard},
the basis of most current VPN and mesh products, derives its session keys from
X25519 alone, so traffic recorded today can be decrypted once a
cryptographically relevant quantum computer exists (``harvest now, decrypt
later''~\cite{mosca2018quantum}). WireGuard's optional pre-shared key (PSK)
offers a way out, and the industry is taking it: Rosenpass refreshes the PSK
every two minutes with a post-quantum key exchange~\cite{rosenpass}, NetBird
embedded Rosenpass in its mesh VPN~\cite{netbirdpq}, and commercial providers
place an ML-KEM-derived secret in the PSK slot when a tunnel is set
up~\cite{mullvad2025pq, nordvpn2024pq, expressvpn2025pq}. These deployments
protect content but keep the trust model: the post-quantum key is negotiated
with the provider's server or set up through a coordination service, and
standalone Rosenpass requires both ends to exchange large static public keys
and reachable endpoints in advance and to run its exchange on a separate UDP
port, which is hard to arrange for devices behind home routers and
carrier-grade NATs~\cite{richter2016cgnat}.

This paper asks whether the last trusted server can be removed without giving
up post-quantum protection or the ability to connect devices behind NATs. Can
two devices owned by one person---or by two people who trust each
other---establish a tunnel that is post-quantum from its first data packet,
keeps refreshing its post-quantum key for as long as it runs, finds a path
through NATs, and needs no account, provider or coordination server that
could learn the device graph or substitute keys?

We present \sys, a personal VPN that answers this question for the common case
and fails visibly otherwise. Two devices pair once through a single 558-byte
encrypted file that can be placed on any untrusted web space, or through a
pasted text code; the decryption key travels only in the link's fragment or in
the code, which the users exchange over a channel they already use. The
pairing transcript seeds a chain of pre-shared keys. All protocol
traffic---STUN queries, authenticated hole-punching probes, a hybrid
ML-KEM-768/X25519 (X-Wing~\cite{barbosa2024xwing}) key exchange every two
minutes, and WireGuard itself---shares one UDP port, so the post-quantum
exchange follows whatever path NAT traversal found, including the user's own
relay when no direct path exists. WireGuard runs unmodified, starts only after
the first post-quantum round, and the tunnel fails closed if the key stops
refreshing. A commit--reveal safety number lets users detect a
man-in-the-middle who obtained the invite. When the user has a server, \sys
uses it as an exit, with IPv6 leak protection on Windows, Linux, macOS and
Android and automatic DNS leak protection on all but macOS, where the user
sets the resolver, and, if both sides opt in, remembers devices so that they
reconnect without new codes. Our contributions are:

\begin{itemize}
\item an analysis of what providers, coordination servers and every party of a
  serverless design can observe and do (\S\ref{sec:threat},
  \S\ref{sec:related});
\item the design of \sys: pairing over untrusted static storage with a
  transcript-bound first key; one socket that carries NAT traversal, relaying,
  a live post-quantum PSK pump and WireGuard; a fail-closed key-install
  discipline; a commit--reveal safety number; and opt-in remembered devices
  whose key update makes copied records detectable (\S\ref{sec:design},
  \S\ref{sec:security});
\item an open-source implementation for Windows, Linux and macOS on x86-64 and
  ARM64 and for Android, including setup scripts for a self-hosted exit
  (\S\ref{sec:impl});
\item an evaluation in a NAT laboratory, in continuous integration on six
  platforms and on real devices and networks, with measured costs, and a NAT
  failure mode, observed on a real network and reproduced in the laboratory,
  in which the order of the first probes decides whether a direct path
  exists; we show that no fixed-TTL workaround covers all topologies
  (\S\ref{sec:eval}).
\end{itemize}

We do not claim the first post-quantum WireGuard~\cite{huelsing2021pqwg,
rosenpass} or the first periodic PSK refresh (Rosenpass refreshes every two
minutes), anonymity (an exit sees destinations; \sys is not
Tor~\cite{dingledine2004tor}), a formal proof of our protocol, or usability
for the general public, which we have not studied with users
(\S\ref{sec:limits}).

\section{Background}
\label{sec:background}

\paragraph{WireGuard and its pre-shared key}
WireGuard implements the Noise IKpsk2 handshake: two peers that know each
other's static X25519 keys run a one-round-trip handshake at least every two
minutes and protect data with ChaCha20-Poly1305~\cite{donenfeld2017wireguard};
its security has been analysed computationally~\cite{dowling2018wireguard,
lipp2019wireguard}. The handshake mixes an optional 32-byte PSK into its key
schedule. If the PSK is secret and uniformly random, the session keys stay
secret against an adversary who later breaks X25519, which is why the PSK slot
is the standard way to retrofit post-quantum confidentiality without changing
WireGuard~\cite{rosenpass, mullvad2025pq}. Post-quantum
WireGuard~\cite{huelsing2021pqwg} instead replaces the handshake's
Diffie--Hellman operations by KEMs; its design was recently re-analysed and
revised~\cite{lafourcade2025wireguard, hashimoto2026revisiting}.

\paragraph{Hybrid KEMs}
ML-KEM, standardised as FIPS~203~\cite{fips203} from
CRYSTALS-Kyber~\cite{bos2018kyber}, is NIST's primary post-quantum key
encapsulation mechanism. Hybrid KEMs combine it with a classical key exchange
so that the result stays secure if either part holds~\cite{giacon2018combiners,
bindel2019hybrid}. X-Wing combines ML-KEM-768 and X25519 with a SHA3-based
combiner proven secure if either component is~\cite{barbosa2024xwing,
xwingdraft}. We use X-Wing through HPKE~\cite{rfc9180} in export-only mode,
which binds a context string into the derived secret, as provided by Go's
standard library~\cite{go126}.

\paragraph{NAT traversal}
Most consumer devices sit behind NATs, increasingly behind two when the access
provider adds a carrier-grade NAT~\cite{richter2016cgnat}. A NAT's mapping can
be endpoint-independent (``easy'') or endpoint-dependent (``hard'',
``symmetric''), and its filtering is often address- and
port-dependent~\cite{rfc4787}. Hole punching connects two peers behind
endpoint-independent NATs: each learns its public mapping from a STUN
server~\cite{rfc8489}, and both send to each other's mapping, so that each NAT
sees outgoing traffic before the peer's packets arrive~\cite{ford2005p2p,
rfc5128, halkes2011puncturing}. ICE~\cite{rfc8445} systematises this, and a
relay (TURN~\cite{rfc8656}) carries traffic when no direct path exists. Some
routers also open ports on request (PCP~\cite{rfc6887}). Mesh VPNs use the
same techniques and let a coordination service carry the candidate
addresses~\cite{tailscale2020nat}.

\paragraph{Short authentication strings}
When two devices exchange keys over a channel an attacker may control, a short
string derived from the exchange and compared by the users detects a
man-in-the-middle with probability $1-2^{-k}$ for $k$ bits ($1-10^{-d}$ for
$d$ decimal digits)---if the attacker cannot choose its messages after seeing
the honest ones. Otherwise it can
\emph{grind}: try many key shares until both sides display the same string.
SAS-based protocols prevent this with commitments~\cite{vaudenay2005sas,
pasini2006sas}, and ZRTP commits to its Diffie--Hellman share by a
hash~\cite{rfc6189}. How people compare such strings, and how often they err,
has been studied for messaging safety numbers~\cite{dechand2016fingerprints,
tan2017unicorns, unger2015sok}.

\section{Threat Model and Goals}
\label{sec:threat}

\paragraph{Setting}
A user owns two or more devices---laptops, desktops, phones and possibly a
rented virtual server (VPS)---and wants an encrypted tunnel between a pair of
them, or wants to send one device's Internet traffic through another (an
\emph{exit}). Pairing is an explicit act by the owner or owners of the two
devices, who share a channel they already use to talk: an end-to-end
encrypted messenger, a phone call, or physical presence.

\paragraph{Adversaries}
We consider:
(i)~an \emph{active network adversary} on any path (local Wi-Fi, access
provider, backbone) who can observe, drop, inject, replay and modify packets;
(ii)~a \emph{quantum recorder} who stores all traffic now and later breaks
X25519 and any other classical public-key primitive, possibly also the
encryption of the messenger that carried the invite;
(iii)~\emph{untrusted infrastructure}: the web space that holds the invite, the
STUN servers, the user's relay and the provider that hosts the user's server,
each of which may read what it handles, log addresses, or misbehave;
(iv)~a \emph{man-in-the-middle with the invite}, who obtained the full link
(for example from a misdirected message) and tries to sit between the
devices; and
(v)~a \emph{thief of a remembered-device record}, who copies a stored record
from a device or a server.
Compromised end devices at the time of use, traffic analysis, networks that
block UDP entirely, and denial of service are out of scope.

\paragraph{Goals}
\begin{description}
\item[G1 Post-quantum confidentiality.] All tunnel data, from the first packet,
  stays confidential against the quantum recorder unless ML-KEM-768 is broken
  \emph{and} the pairing secret leaks (for a resumed session of remembered
  devices: the pairing secret or a stored record key).
\item[G2 Authentication.] Only the two paired devices can complete a tunnel; a
  man-in-the-middle with the invite is detected with probability at least
  $1-10^{-6}$ per attempt when the users compare the safety number. Resumed
  sessions are authenticated by the stored record instead (G7).
\item[G3 No trusted third party.] No account exists; no server that the
  protocol uses learns the device graph, holds keys or can add devices; such
  infrastructure can at worst deny service. The users' messenger is not part
  of the protocol, but it carries the pairing secret (Table~\ref{tab:observers}).
\item[G4 Reachability.] Devices behind NATs connect without opening ports,
  with the user's own relay as a fallback.
\item[G5 Fail closed.] There is no classical-only mode, no tunnel data without
  a post-quantum key, and teardown when the key stops refreshing.
\item[G6 Deployability.] Commodity operating systems, no kernel changes,
  setup by non-experts, and convenience features that are off by default.
\item[G7 Remembered devices.] One-time pairing stores nothing. Neither a lost
  packet nor a copy's reconnection locks the device out, and reconnections
  carry no fixed identifier. A stolen record lets its holder start sessions
  as the device until key updates retire it, after which its use is
  reported; it does not decrypt recorded past sessions unless ML-KEM-768 is
  broken (\S\ref{sec:remember}, \S\ref{sec:security}).
\end{description}

Table~\ref{tab:observers} lists what each party can learn and do in \sys, and
contrasts it with the two architectures it replaces.

\begin{table}
  \caption{What each party observes and can do. The last two rows are the
  architectures \sys replaces.}
  \label{tab:observers}
  \small
  \begin{tabular}{@{}p{0.26\columnwidth}p{0.40\columnwidth}p{0.23\columnwidth}@{}}
    \toprule
    Party & Observes & Worst case \\
    \midrule
    Web space with the invite & Upload and download addresses and times; a
      file of fixed size (558\,B) & Delete or replace it: pairing fails \\
    Users' messenger & The link with the pairing secret, and the reply code;
      with the secret it can decrypt both bundles: both devices' WireGuard keys
      and all their candidate addresses & Read them undetected;
      man-in-the-middle, detected by the safety number \\
    STUN servers & Public address and time & Lie: path search fails \\
    Networks on the path & Both public addresses, volume, timing & Drop
      packets \\
    User's relay (optional) and its hosting provider & Both public addresses,
      timing and volume until a direct path is found & Drop or delay \\
    User's exit (optional) and its hosting provider & Destinations and
      unencrypted content, as at any exit & As an access provider \\
    The paired peer & Its WireGuard key and all its candidate addresses (LAN,
      global IPv6, public, port mapping, relay) & ---\\
    \midrule
    Commercial VPN provider & Destinations, address, payment identity &
      Observe, log, inject \\
    Mesh coordination server & Device list, public keys, endpoints, online
      times & Add keys and devices\textsuperscript{a} \\
    \bottomrule
  \end{tabular}\\[2pt]
  \raggedright\footnotesize\textsuperscript{a}Unless node keys are signed by the
  user, as with Tailnet Lock~\cite{tailnetlock}.
\end{table}

\section{Design}
\label{sec:design}

\begin{figure}[t]
  \centering
  \resizebox{\columnwidth}{!}{%
  \begin{tikzpicture}[font=\scriptsize,
    dev/.style={draw, rounded corners, fill=black!6, minimum width=17mm, minimum height=8mm, align=center},
    nat/.style={draw, fill=white, minimum width=8mm, minimum height=5mm, align=center},
    srv/.style={draw, dashed, rounded corners, minimum width=24mm, minimum height=7mm, align=center},
    >={Stealth[length=1.6mm]}]
    \node[dev] (A) at (0,0) {Device A\\(inviter)};
    \node[dev] (B) at (6.6,0) {Device B\\(joiner)};
    \node[nat] (NA) at (1.75,0) {NAT};
    \node[nat] (NB) at (4.85,0) {NAT};
    \node[srv] (H) at (3.3,2.0) {any web space (untrusted)\\558-byte encrypted invite};
    \node[srv] (S) at (3.3,-2.0) {user's server (optional)\\relay (ciphertext only) or exit};
    \draw[->] (A.north) |- node[above, pos=0.72] {upload} (H.west);
    \draw[->] (H.east) -| node[above, pos=0.28] {download} (B.north);
    \draw[<->, dotted, thick] (A.north east) to[bend left=14]
      node[above, align=center] {messenger: link with secret, reply code} (B.north west);
    \draw[line width=1.4pt] (A.east) -- (NA.west);
    \draw[line width=1.4pt] (NA.east) -- (NB.west);
    \draw[line width=1.4pt] (NB.east) -- (B.west);
    \node[anchor=north, align=center] at (3.3,-0.28)
      {one UDP port:\\STUN, probes,\\PQ pump, WireGuard};
    \draw[dashed] (NA.south) |- (S.west);
    \draw[dashed] (NB.south) |- (S.east);
  \end{tikzpicture}}
  \caption{Architecture of \sys. Only the two devices hold keys; the web
  space, the STUN servers (not shown) and the optional relay handle only
  encrypted data. (Drawn with AI assistance; see AI Use.)}
  \Description{Two devices, A on the left and B on the right, each behind a
  NAT box, are joined by a thick line labelled as one UDP port that carries
  STUN, probes, the post-quantum pump and WireGuard. Above them, A uploads to
  and B downloads from a dashed box for any untrusted web space holding the
  558-byte encrypted invite. A dotted curved double arrow between the devices
  stands for the messenger that carries the link with the secret and the
  reply code. Below, dashed lines from both NATs lead to an optional user
  server that acts as a relay, which carries ciphertext only, or as an
  exit.}
  \label{fig:arch}
\end{figure}
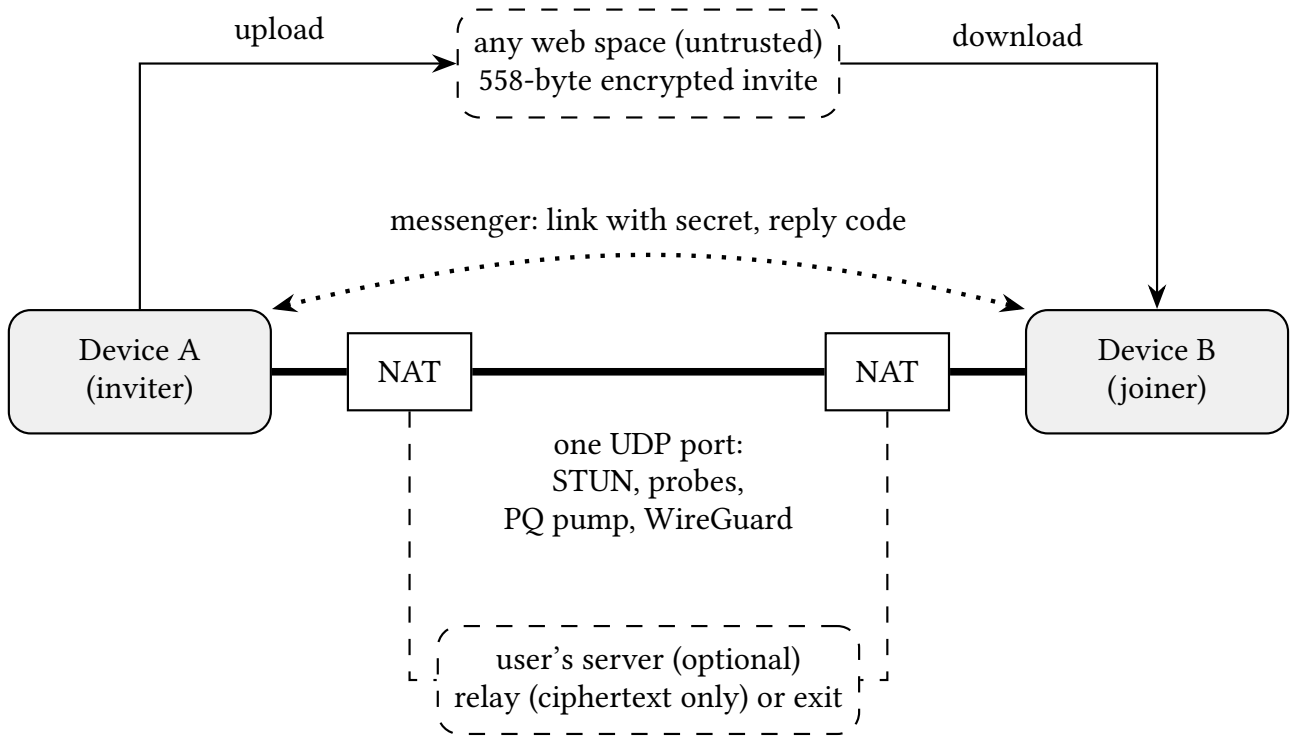

Each device runs the same program (Figure~\ref{fig:arch}). A pairing has an
\emph{inviter} and a \emph{joiner}; independently of that, the device whose
WireGuard public key is bytewise lower is the \emph{pump initiator}~$I$ and the
other the \emph{responder}~$R$. The protocol has three planes: rendezvous
(minutes, under 1\,kB, through storage or text), control (authenticated
probes, key exchange, pings) and data (WireGuard). Control and data share one
UDP port per address family. Every key-derivation label below carries a
protocol and version prefix, which we omit; $\Hf$ is SHA-256, and
$\Ext(\mathit{salt}, \mathit{ikm})$ and $\Exp(\mathit{key}, \mathit{info})$
are HKDF-SHA256~\cite{rfc5869}, where $\Exp$ returns 32 bytes unless a length
is given. Integers such as the epoch number $n$ are encoded as 64-bit
little-endian values. Sizes of messages are body sizes; sizes ``on the wire''
are UDP payloads including all framing. Appendix~\ref{sec:alternatives}
explains why we chose these mechanisms over the alternatives: a PAKE, static
post-quantum keys, a separate key-exchange port, a three-message pump and a
modified WireGuard.

\subsection{Pairing Over Untrusted Storage}
\label{sec:pairing}

The inviter draws a 32-byte pairing secret $S$ and a fresh X25519 WireGuard key
pair, and gathers up to eight candidate addresses: LAN addresses, global IPv6
addresses, the server-reflexive address reported by two STUN servers, a port
mapping obtained from the router with PCP, NAT-PMP or UPnP, and optionally the
user's relay. It encrypts them, with a session identifier and an expiry
(10\,minutes by default), into a fixed-size invite: a 30-byte header (magic,
version, kind and a 24-byte nonce), 512 bytes of zero-padded plaintext and a
16-byte tag, 558 bytes in total, under XChaCha20-Poly1305 with the header as
associated data and the key
$k_{ab} = \Exp(\mathit{prk}, \lbl{bundle a2b})$, where
$\mathit{prk} = \Ext(\lbl{pairing}, S)$. The padding hides how many addresses
the inviter has. The inviter uploads the file to any web space and shares the
link \texttt{https://host/<random name>\#k=<S>}, with $S$ in base32 in the
URL fragment, which HTTP clients do not send; the host never sees $S$.
Without a web space, invite and secret travel together as one 802-character
text code.

The joiner decrypts the invite and answers with a 270-byte reply carrying its
own WireGuard key and candidates under $k_{ba}$, shown as a 365-character code
that the user sends back. The inviter accepts exactly one valid reply per
invite. Both then compute
\begin{align}
  th_0 &= \Hf(\mathit{invite} \cat \mathit{reply}), &
  psk_0 &= \Exp(\mathit{prk}, \lbl{psk 0} \cat th_0),
  \label{eq:psk0}
\end{align}
over the decrypted, padded plaintexts, so the first chain key binds both
WireGuard keys, both candidate lists and the session identifier: the devices
agree on $psk_0$ only if they saw the same pairing. A replaced, replayed or
expired file fails authentication or validation; an invite cannot be accepted
as a reply because the kind byte is authenticated. $psk_0$ keys only the
control channel, never tunnel data (\S\ref{sec:pump}).

\subsection{One Socket for Everything}
\label{sec:socket}

Using one UDP port for STUN, probes, key exchange and WireGuard is what makes
the design work through NATs: the mapping that STUN discovers and the probes
open is exactly the one that the key exchange and WireGuard later use. The
multiplexer classifies every datagram by its first bytes: STUN success or
error responses (with the magic cookie), WireGuard messages (types 1--4
followed by three zero bytes), control messages (types \texttt{0x50}--\texttt{0x5F}),
and anything else, which is dropped. The classes cannot overlap, and nothing
unauthenticated is ever answered, so the port looks closed to scanners.
Control packets carry a 12-byte header (type, flags, 16-bit epoch and 64-bit
counter) as associated data and are encrypted with ChaCha20-Poly1305 under
per-direction keys derived from their epoch's chain key; the nonce is four
zero bytes followed by the counter. Each epoch's key set has its own counters
and its own 2048-packet replay window, and a datagram is at most 1200 bytes,
28 of them header and tag. The two messages that can be larger always carry a
6-byte fragment header (message identifier, index and count) and are split
into individually authenticated fragments, which are buffered only after
authentication.

\paragraph{Path discovery}
Each side probes every candidate of the other every 150\,ms for 15\,s, then
every 2\,s until a deadline (for the joiner, the invite's expiry). The joiner's slow phase matters: a person
may take minutes to paste the reply code, and the joiner's outgoing probes
keep its own NAT mapping open for the inviter's later burst. Each
authenticated probe is answered once, to its source address, and the answer
reports that address, which gives peer-reflexive candidates. As in ICE's
triggered checks~\cite{rfc8445}, an authenticated probe from an unknown address
makes that address a probe target; this lets a peer with a public address
reach one behind an endpoint-dependent NAT, whose advertised port is useless.
After the first working path, a side waits 300\,ms for a better one and locks
the best. An authenticated control packet from a new source address whose
counter is the highest yet seen in its epoch's key set moves the endpoint,
following NAT rebinding as WireGuard does; an exit client restricts this
(\S\ref{sec:exit}).

\paragraph{Silence is not loss}
Each side sends an encrypted ping every second while the other answers. A
phone with its screen off runs, and sends, nothing for minutes, but only the
joiner can be a phone (the app always joins or reconnects; a server invites
or serves), so the two sides judge silence differently. The inviter keeps
the session when its peer falls silent: after 60\,s it says so once and
pings only every 25\,s, says when the peer is back, and ends only after
30\,minutes of silence by the wall clock, when the post-quantum key would be
too old anyway. The joiner counts only the time it actually ran (its own
suspension does not count) and ends after a minute of that, because then the
inviter is gone, for example because its terminal was closed; a closed
terminal also makes the inviter tell its peer at once. The Android app then
reconnects by itself to a remembered server (\S\ref{sec:impl}).

\paragraph{Relay}
When no direct path exists, traffic can go through a relay that the user runs
on any reachable server. The relay owns a key $K_r$, which the user copies to
the devices that offer it. The inviter adds to its invite a relay candidate
and a 24-byte ticket $e \cat\allowbreak \mathsf{HMAC}(K_r, \lbl{relay} \cat
\mathit{sid} \cat e)_{[0..16)}$, where $e$ is an expiry and $\mathit{sid}$ the
session identifier. Each peer binds its role with the ticket, after which the
relay forwards datagrams between the two bound addresses without reading
them: they are WireGuard and control packets, end-to-end encrypted and
authenticated by the peers. A request without a valid ticket gets no answer,
so the relay is not open to strangers. A relayed path has the lowest
priority, so any direct path that answers within the settling time wins.

\subsection{The Live Post-Quantum PSK Pump}
\label{sec:pump}

\begin{figure}[t]
  \centering
  \resizebox{\columnwidth}{!}{%
  \begin{tikzpicture}[font=\scriptsize, >={Stealth[length=1.6mm]}]
    \def\L{0} \def\R{7.4}
    \node[draw, rounded corners, fill=black!6, align=center] at (\L,0.45) {A: inviter, $I$};
    \node[draw, rounded corners, fill=black!6, align=center] at (\R,0.45) {B: joiner, $R$};
    \draw[black!40] (\L,0.1) -- (\L,-9.0);
    \draw[black!40] (\R,0.1) -- (\R,-9.0);
    \draw[->, dashed] (\L,-0.3) -- node[above] {invite (558\,B) via web space, link via messenger} (\R,-0.5);
    \draw[->, dashed] (\R,-0.9) -- node[above] {reply code (365 characters) via messenger} (\L,-1.1);
    \node[align=center, fill=white] at (3.7,-1.55) {\emph{both:} $th_0$, $psk_0$ (Eq.~\ref{eq:psk0})};
    \draw[<->] (\L,-2.0) -- node[above] {\msg{PROBE} / \msg{PROBE\_REPLY} (37\,B / 55\,B), epoch 0} (\R,-2.0);
    \node[align=center, fill=white] at (3.7,-2.45) {\emph{both:} path locked};
    \draw[->] (\L,-2.9) -- node[above] {\msg{PUMP\_PK} $\{c, ek\}$ (1200\,B + 116\,B), epoch 0} (\R,-3.1);
    \draw[->] (\R,-3.5) -- node[above] {\msg{PUMP\_CT} $\{\mathit{enc}, \mathit{conf}_R\}$ (1186\,B), epoch 0} (\L,-3.7);
    \draw[->] (\L,-4.1) -- node[above] {\msg{PUMP\_ACK} $\{\nu_I, \mathit{conf}_I\}$ (92\,B), epoch 1} (\R,-4.3);
    \node[anchor=east, align=right] at (\R-0.1,-4.75) {B installs $psk_1$};
    \draw[->] (\R,-5.1) -- node[above] {\msg{PUMP\_DONE} (28\,B), epoch 1} (\L,-5.3);
    \node[anchor=west, align=left] at (\L+0.1,-5.75) {A installs $psk_1$};
    \node[align=center, fill=white] at (3.7,-6.25) {\emph{both:} safety number shown; \msg{OVERLAY} agrees on the range;\\WireGuard starts};
    \draw[->] (\R,-6.7) -- node[above] {WireGuard handshake initiation (only $R$ initiates)} (\L,-6.9);
    \draw[->] (\L,-7.25) -- node[above] {WireGuard handshake response} (\R,-7.45);
    \draw[<->, line width=1.2pt] (\L,-7.95) -- node[above] {tunnel data, PSK $= \mathit{wgpsk}_1$} (\R,-7.95);
    \node[align=center, fill=white] at (3.7,-8.6) {every $120\pm10$\,s: PK, CT, ACK, DONE $\Rightarrow psk_{n+1}$;\\WireGuard's PSK becomes $\mathit{wgpsk}_{n+1}$};
  \end{tikzpicture}}
  \caption{Pairing, path discovery and the first pump round. Dashed arrows go
  through the rendezvous plane, solid ones through the shared UDP socket;
  sizes are on the wire. The roles $I$ and $R$ follow from the WireGuard
  keys; here A is $I$. (Drawn with AI assistance; see AI Use.)}
  \Description{A sequence diagram with two vertical lifelines, device A
  (inviter, pump initiator) on the left and device B (joiner, responder) on
  the right. From top to bottom: a dashed arrow from A to B for the invite via
  web space and link; a dashed arrow from B to A for the reply code; a note
  that both derive th0 and psk0; a double arrow for probes and probe replies;
  a note that the path is locked; then four solid arrows for the pump: PUMP_PK
  from A to B in epoch 0, PUMP_CT from B to A, PUMP_ACK from A to B in epoch 1,
  after which B installs psk1, and PUMP_DONE from B to A, after which A
  installs psk1. A note says both show the safety number, agree on the
  overlay range with an OVERLAY message and start WireGuard. Then B sends the WireGuard
  handshake initiation, A responds, and a thick double arrow shows tunnel data
  under wgpsk1. A final note says the four pump messages repeat every 120 plus
  or minus 10 seconds.}
  \label{fig:seq}
\end{figure}
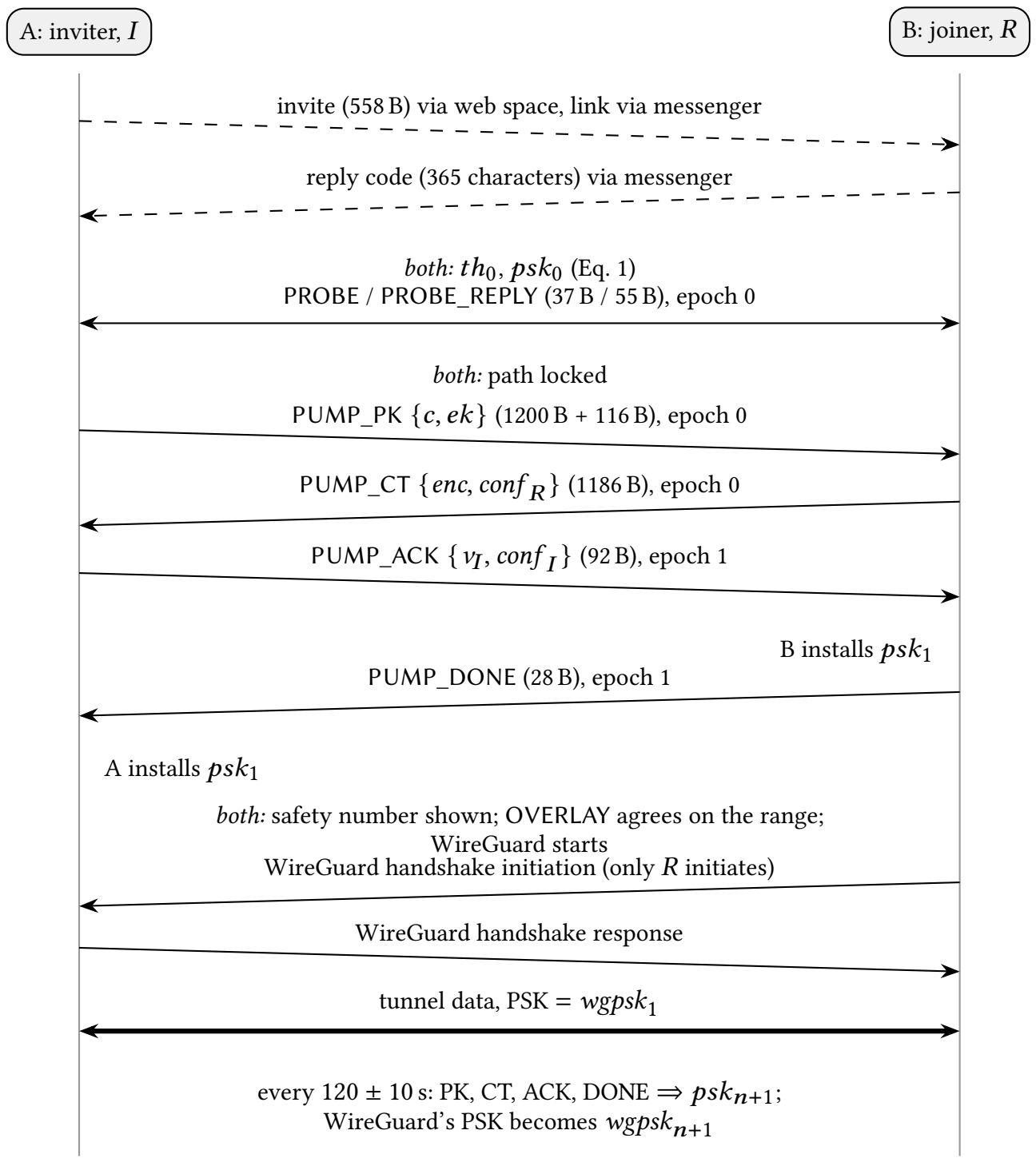

Every $120 \pm 10$\,s the pump turns the chain key $psk_n$ into $psk_{n+1}$
with one X-Wing exchange inside the authenticated control channel
(Figure~\ref{fig:seq}). $I$ draws a fresh X-Wing key pair $(sk_e, ek)$ and a
32-byte nonce $\nu_I$ and sends $\msg{PUMP\_PK}(c, ek)$ with
$c = \Hf(\lbl{commit} \cat \nu_I)$, a 1248-byte body sent as two fragments
(1200 and 116 bytes on the wire). $R$ encapsulates to $ek$ with HPKE in
export-only mode and context $\lbl{pump} \cat n \cat th_n$, exports a 32-byte
secret $ss_n$, and answers $\msg{PUMP\_CT}(\mathit{enc}, \mathit{conf}_R)$, a
1152-byte body (1186 bytes on the wire). Both compute
\begin{align}
  th_{n+1} &= \Hf(th_n \cat n \cat c \cat ek \cat \mathit{enc}),\nonumber\\
  psk_{n+1} &= \Exp(\Ext(psk_n, ss_n), \lbl{psk} \cat th_{n+1}),
  \label{eq:pump}
\end{align}
and $I$ answers with $\msg{PUMP\_ACK}(\nu_I, \mathit{conf}_I)$ (64 bytes; 92
on the wire), already under the keys of epoch $n+1$; $R$ verifies the
commitment and $\mathit{conf}_I$ and confirms with an empty
$\msg{PUMP\_DONE}$ (28 bytes on the wire). With
$k_c = \Exp(psk_{n+1}, \lbl{confirm})$, the confirmations are
\begin{align*}
  \mathit{conf}_R &= \mathsf{HMAC}(k_c, \lbl{confirm R} \cat th_{n+1}),\\
  \mathit{conf}_I &= \mathsf{HMAC}(k_c, \lbl{confirm I} \cat th_{n+1} \cat \nu_I),
\end{align*}
so $R$ computes $\mathit{conf}_R$ before $\nu_I$ is revealed. WireGuard's PSK
in epoch $n$ is
$\mathit{wgpsk}_n = \Exp(psk_n, \lbl{wg psk})$, separate from the control
keys. Recovering $psk_{n+1}$ requires both $psk_n$ and $ss_n$, so an adversary
must know some earlier chain key \emph{and} break X-Wing in every round since.

\paragraph{Loss and install discipline}
Only $I$ retransmits (after 1, 2, 4 and 8\,s, then every 8\,s); $R$ answers
duplicates from a cache and never encapsulates twice, the loss-handling
pattern of Rosenpass~\cite{rosenpass}. Deriving $psk_{n+1}$ only
\emph{stages} the key set of epoch $n+1$: $I$ uses it to send
\msg{PUMP\_ACK}, $R$ only to receive, and both keep sending everything else
under epoch $n$. \emph{Installing} makes the staged set current, and the
previous set then accepts late packets for 30\,s. A side installs a new epoch
only when it holds proof that the other side will reach the same key: $R$
installs on a
verified \msg{PUMP\_ACK}, which shows that $I$ derived $psk_{n+1}$ and will
retransmit until it hears from $R$; $I$ installs on \msg{PUMP\_DONE} or on any
authenticated packet from $R$ under epoch $n+1$. Timers never install
anything, so lost messages can delay the peers but never desynchronise them.
Installing an epoch sets WireGuard's PSK through its configuration interface,
which does not touch established WireGuard sessions. A WireGuard handshake
that happens to fall into the half round trip in which the two peers hold
different PSKs fails and is retried by WireGuard after 5\,s, while the current
session keeps carrying data.

\paragraph{Post-quantum from the first packet}
No WireGuard device exists before epoch~1. Round~0 runs as soon as the path is
locked, and only its result, $\mathit{wgpsk}_1$, becomes WireGuard's first
PSK. Tunnel data is therefore never protected by $psk_0$ alone. This matters
because $S$ travelled through the users' messenger: if that messenger's
encryption is broken later, the adversary still has to break ML-KEM-768 for
round~0. Until round~0 completes, both devices report that they are waiting
for the post-quantum key exchange, never that they are connected.

\paragraph{Fail closed}
There is no classical-only mode and no negotiation; the protocol version is
bound into every key-derivation label. If round~0 does not complete within
30\,s, the session ends with a message that distinguishes a network that drops
the 1.2\,kB key-exchange datagrams (small probes passed) from a one-way path
(no pump message arrived at all). If no round completes for 10\,minutes, the
user is warned; after 30\,minutes the session ends. This mirrors Rosenpass,
which overwrites WireGuard's PSK with a random value when its key times
out~\cite{rosenpass}.

\subsection{Commit--Reveal Safety Number}
\label{sec:sas}

After round~0 both devices display a six-digit number
\[
  \mathit{SN} = \Exp(\Ext(\lbl{sas}, th_1 \cat \nu_I), \lbl{sas}, 8) \bmod 10^6,
\]
where the eight output bytes are read as a little-endian integer; the users
can compare it by voice or in person, which is recommended whenever the link
travelled through a channel they do not fully trust. $th_1$ covers both
WireGuard keys, both candidate lists, $ek$, $\mathit{enc}$ and the commitment.
Without the commitment, a man-in-the-middle who holds $S$ and runs one session
with each device could, for example as responder, try about $10^6$
encapsulations---minutes of CPU time on one core (\S\ref{sec:cost})---until
its two sessions display the same number. With it, $I$ is bound to $\nu_I$
before it sees $\mathit{enc}$, $R$ chooses $\mathit{enc}$ without knowing
$\nu_I$, and each side accepts only one \msg{PUMP\_PK} ($R$) or \msg{PUMP\_CT}
($I$) per round. This is the commitment defence of SAS-based protocols~\cite{vaudenay2005sas,
rfc6189} placed inside the KEM-based pump, at the cost of one hash and 32
bytes; we analyse it in \S\ref{sec:sec-auth}.

\subsection{Exit Through the User's Own Server}
\label{sec:exit}

After round~0 the peers exchange an 8-byte \msg{OVERLAY} message that agrees on
a private /24 for the tunnel---eight candidates derived from $th_1$, from which
both pick the first that collides with neither device's interfaces and
routes---and carries flags. Each side resends it every second until the other
confirms receipt, and gives up after 10\,s; the inviter takes host address
.1 and the joiner .2, and a side creates its WireGuard device at the later of
installing epoch~1 and agreeing on the range. The exit is on only if one side
offers it (with a
legal warning at consent) and the other wants it. The exit server (Linux)
enables forwarding and masquerading for the tunnel range and restores both
when its last session ends. The exit client routes all IPv4 traffic into the
tunnel with the two halves 0.0.0.0/1 and 128.0.0.0/1, which are more specific
than the default route and so leave it untouched; routes the IPv6 halves into
the tunnel, where they are dropped because the exit carries no IPv6; and pins
a host route for the peer's own address through the previous path. Because
the outer source address of a datagram is not authenticated, the pin may only
cover an address the exit \emph{announced}: a candidate in the authenticated
bundles, the pairing's relay, or the server address a remembered device
dialled. A desktop exit client therefore follows a roaming exit only to a
new port of its address or to another announced address, ignores packets
from anywhere else, and sets no routes at all if the path itself is at an
unannounced address. (On Android the system's VPN service keeps the tunnel's
own socket outside the tunnel without a pin.) DNS is forced into the tunnel: on Linux through
systemd-resolved, on Windows by giving the tunnel adapter its resolvers and
metric~1 and adding a Name Resolution Policy Table rule for the root
namespace, and on Android through the system's VPN service~\cite{androidvpn};
on macOS the user is told to set it. These measures target the leak classes
found in commercial VPN clients~\cite{perta2015glance, ramesh2022vpnalyzer}.
A Linux server can carry several devices at once, each in its own range.

\subsection{Remembered Devices (Opt-In)}
\label{sec:remember}

One-time pairing stores nothing and stays the default. If both devices opt
in---a server must enable it, and the device consents---each stores a record
once epoch~1 is installed on a direct path: a key $K$ and an identifier that
only names the record files, both derived from $\mathit{wgpsk}_1$ and $th_0$.
The server then listens on a fixed UDP port. To reconnect, the client sends
\msg{RESUME} (99 bytes): a 16-byte tag
$\Exp(\Ext(\lbl{resume}, K),\allowbreak \lbl{resume tag}, 16)$, a fresh 24-byte nonce
$\nu_c$ and, encrypted and authenticated under a key derived from $K$, its
clock and a fresh WireGuard key $w_c$. The tag changes with every key
update, so an observer cannot link a device's reconnections by a fixed
identifier; the server finds the device and the key by the tag. The server
answers with \msg{RESUMED} (101 bytes):
its own nonce $\nu_s$, a fresh WireGuard key $w_s$ and the port of a new
session socket (Appendix~\ref{app:protocol} gives the construction). Both
derive
\begin{align}
  psk_0 &= \Exp\bigl(\Ext(\lbl{resume psk}, K),\nonumber\\
        &\qquad\quad \lbl{resume psk} \cat \nu_c \cat \nu_s \cat w_c \cat w_s\bigr),\nonumber\\
  th_0  &= \Hf(\lbl{resume th} \cat \msg{RESUME} \cat \msg{RESUMED}),
  \label{eq:resume}
\end{align}
and the session proceeds exactly as after a pairing: probes, round~0,
overlay, WireGuard and, if wanted, the exit. The server answers only a
\msg{RESUME} whose tag belongs to a current key of a stored device, that key
opens it, and its time lies within 120\,s of the server's. A repeated
\msg{RESUME} (same $\nu_c$) within five minutes gets the cached \msg{RESUMED}
and starts nothing; an older one fails the time check. Anything else gets no
answer.

\paragraph{Key update}
Once a resumed session installs epoch~1, each side computes
\[
  K' = \Exp\bigl(\Ext(K, \mathit{wgpsk}_1), \lbl{remember next}\bigr)
\]
from the key $K$ it used. Neither side can know that the other has done the
same, because the two install half a round trip apart and the session may end
in between, so neither drops a key the other may still use. The client keeps
its confirmed key beside $K'$, tries $K'$ first and, after 3\,s without an
answer, alternates with the confirmed key; the answer tells which key the
server holds. The server keeps its confirmed key and every successor that a
session derived from it (at most four), because a device and a copy of its
record may both reconnect with the confirmed key and derive different
successors. The first successor that a \msg{RESUME} uses becomes the
confirmed key; the old key and the other successors are retired. The server
keeps the last eight retired keys only to recognise them: an authentic,
fresh \msg{RESUME} under a retired key needs a copy of an old record and is
reported to the server's operator. A copy is thus refused, and reported, from
the legitimate device's second reconnection after the copy was taken---the
first derives the successor, the second uses it.

\section{Security Analysis}
\label{sec:security}

We argue informally, goal by goal; a machine-checked model is future work
(\S\ref{sec:limits}).

\paragraph{G1: post-quantum confidentiality}
Tunnel data in epoch $k \ge 1$ is protected by WireGuard keys that mix in
$\mathit{wgpsk}_k$. WireGuard's key schedule hashes the PSK into its chaining
key before deriving session keys, so an adversary who learns every
Diffie--Hellman value but not the PSK learns nothing about the session keys;
this is the premise of every PSK-based post-quantum WireGuard
deployment~\cite{rosenpass, mullvad2025pq, expressvpn2025pq}. By
Equation~\eqref{eq:pump}, $\mathit{wgpsk}_k$ depends on $psk_0$ and on
$ss_0, \dots, ss_{k-1}$. An adversary who never learns $S$ cannot compute
$psk_0$, a pseudorandom function of a 32-byte secret, and therefore no chain
key, even if it breaks every X-Wing exchange. An adversary who later learns
$S$, for example by breaking the messenger, also needs $ss_0$; since it can
break X25519, this requires breaking ML-KEM-768, under which X-Wing remains
secure~\cite{barbosa2024xwing}. Both cases rely on HKDF's HMAC behaving as a
\emph{dual} PRF: in Equation~\eqref{eq:pump} it is keyed with $psk_n$ as salt,
secret in the first case, and fed $ss_n$ as input, secret in the second; this
is the standard assumption for such key schedules, recently examined for
HMAC~\cite{backendal2023dualprf}. G1 thus holds unless ML-KEM-768 is broken
and $S$ leaks. For a resumed session, $psk_0$ (Equation~\eqref{eq:resume}) is
a function of the record key $K$ instead of $S$; since $K$ derives from a
previous session's $\mathit{wgpsk}_1$, G1 then holds unless ML-KEM-768 is
broken and $K$ or the original $S$ leaks. Because each round uses a fresh
X-Wing key pair that is discarded after decapsulation, and HKDF is one-way, an
adversary who compromises a device in epoch $n$ learns the traffic of that
epoch but not earlier chain keys. A \emph{passive} one loses access again once
the next round has completed \emph{and} WireGuard has run its next handshake,
which mixes in the new PSK; installing a PSK does not change WireGuard's
current session keys, so this takes up to about two more minutes
(post-compromise security~\cite{cohngordon2016pcs}). An active adversary that
holds $psk_n$ can stay in the middle of later rounds: this is the price of
authenticating the pump with the chain key rather than with static keys
(Appendix~\ref{sec:alternatives}).

\paragraph{G2: authentication}
\label{sec:sec-auth}
All control traffic is authenticated under keys derived from $S$, and the
WireGuard static keys arrive in authenticated bundles, so without $S$ an
active adversary---even one who breaks X25519 in real time---can only deny
service: impersonating a peer requires the symmetric chain key. An adversary
who obtains the link races the real joiner: the invite is single use and
expires, so a successful impersonation makes the real joiner fail visibly. A
full man-in-the-middle $M$ must run one session with each device---which
includes replacing the reply code that reaches the inviter, since $th_0$
binds both bundles---and needs the two safety numbers to match. $M$ chooses
its own WireGuard keys, so it can pick its pump role ($I$ or $R$) in each
session, and because pairing is asynchronous it can finish one session before
starting the other, learning that session's number. Consider the session that
$M$ completes last, whose number must hit a known target. If $M$ is $R$
there, it must send its one accepted \msg{PUMP\_CT} while the honest
initiator's $\nu_I$ is still hidden by the commitment $c$; if $M$ is $I$, $c$
binds it to $\nu_I$ and $ek$ before the honest responder draws its one
encapsulation $\mathit{enc}$. In all four role combinations, and also when
$M$ interleaves the sessions, the last number is thus an HKDF output over a
transcript containing a value that $M$ could neither choose nor predict when
it made its last choice. Modelling HKDF as a random oracle and the commitment
as hiding and binding, the two numbers match with probability $10^{-6}$. A
failed round~0 ends the session, and each invite admits one reply, so every
further attempt needs a new invite that the users see. The argument assumes
that the users compare the numbers; usability
studies of fingerprint comparison~\cite{dechand2016fingerprints,
tan2017unicorns} suggest that six digits read aloud are among the more
reliable formats, but we have not measured this.

\paragraph{G3: no trusted third party}
The web space sees one fixed-size AEAD ciphertext under a key it never sees,
plus the two addresses that uploaded and downloaded it; it can delete or
replace the file, which only makes pairing fail (the tag, the expiry, the
single use and the session binding reject replacements and replays). It
cannot link the pairing to later sessions, which use other paths. Users who
prefer not to involve any host use the text code. STUN servers learn a
device's public address; a lying server only wastes probes, which are
authenticated. The relay holds only $K_r$; it learns both devices' addresses,
timing and volume while it forwards, and nothing once a direct path is found.
No party that the protocol uses learns the set of devices a user owns, and
none can add a device: a device enters a pairing only through a reply
authenticated under $S$, and the inviter accepts one reply per invite. The
messenger is different: whoever can read its messages learns $S$ and the reply
code, and can therefore decrypt both bundles \emph{passively}, learning both
devices' WireGuard keys and candidate addresses without changing the
transcript, so the safety number cannot reveal it. This is why the link
should travel over an end-to-end encrypted channel. The exit, when used, sees
destinations as any exit does; with \sys it is the user's own server, but the
provider that hosts it can observe its traffic, and that of a relay.

\paragraph{G5: fail closed and downgrade}
There is no negotiation, so there is nothing to downgrade: bundles carry a
version byte that must match, and control packets of another version fail
authentication. No timer installs keys, round~0 has a deadline, and a stalled
pump ends the session after 30\,minutes.

\paragraph{G7: remembered devices}
A copied record lets its holder start sessions as the device until key
updates retire it (\S\ref{sec:remember}), but not decrypt recorded earlier
sessions, since each resumed session runs a fresh X-Wing round before data
flows. Because neither side drops a key the other may still use, neither a
lost packet nor a copy's reconnection locks the device out. If the client,
as pump responder, installs epoch~1 and the session is lost before the
server installs it, the client falls back to its confirmed key; a copy that
reconnects with the confirmed key adds its own successor without replacing
the device's. A copy of the \emph{current} record is indistinguishable from
the device until one of them moves on; whichever then uses a retired key is
refused and reported, so the owner learns that the record was copied and can
revoke it. Reports are accurate: only an authentic, fresh message under a
retired key triggers one, while garbage, a forged body under a tag copied
from the network, and replays are dropped silently. The tag changes with
every key update, so reconnections are not linkable by an identifier; an
observer of the server's port still sees addresses and timing. We found the
lockout and the fixed identifier while preparing this paper and fixed both
in the evaluated version; regression tests reproduce the lost window end to
end and the copy's reconnection, and fail without the fixes. Records are
readable only by the administrator, the listener answers nothing else, and
its cached answer to a replay is barely larger than the request (101 versus
99 bytes).

\paragraph{Exit leaks}
IPv6 and DNS (except on macOS) are forced into the tunnel or dropped; we test
both on every supported platform (\S\ref{sec:exit-eval}). Route-based desktop
clients, including ours, remain exposed to local networks that abuse routing
tables to exclude traffic from the tunnel~\cite{xue2023bypassing}, and to the
inference attacks of Tolley et al.~\cite{tolley2021blind}. Roaming interacts
with the exit client's pin. As in WireGuard, the outer source address of a
datagram is not authenticated, so an earlier version that moved the pin to
the source of any authenticated packet let an on-path adversary on the
client's network choose an address whose traffic bypassed the tunnel, by
rewriting the source of one packet from the exit. We found this while
preparing this paper and fixed it as described in \S\ref{sec:exit}: the pin
covers only addresses the exit announced in authenticated messages. A
regression test performs exactly this rewrite and fails without the fix. What
remains is denial of service: an adversary that rewrites addresses can still
misdirect packets.

\paragraph{Implementation}
Go cannot guarantee erasure: the garbage collector may copy secrets before we
clear them, and the X-Wing private key inside the standard library cannot be
wiped by the caller. Every parser of untrusted input is fuzzed, including the
remembered-device messages that a server parses on its persistent listener
(\S\ref{sec:impl}); the glue code has not been audited.

\section{Implementation}
\label{sec:impl}

\sys is a single statically linked Go program (7.5--8.4\,MiB, without
debugging information) for Windows, Linux and macOS on x86-64 and ARM64. It
embeds wireguard-go~\cite{wireguardgo} unmodified: our multiplexer implements
wireguard-go's \texttt{Bind} interface, so WireGuard shares the socket with
STUN and the control channel. The multiplexer keeps its own reader goroutines
because wireguard-go closes and reopens its bind whenever the device goes down
and up, and the control channel must keep working meanwhile; the cost is one
copy and one queue hop per WireGuard packet (\S\ref{sec:cost}). X-Wing, HKDF
and X25519 come from Go's standard library (\texttt{crypto/hpke},
\texttt{crypto/hkdf}, \texttt{crypto/ecdh}), (X)ChaCha20-Poly1305 from
\texttt{golang.org/x/crypto}. Each session is one event loop; the pump, the
control channel, the bundle parser and the overlay choice are pure state
machines without input/output or clock, which makes them testable and
fuzzable.

The code base has about 13{,}700 lines of Go and 8{,}700 lines of tests (173
test functions). Ten fuzz targets cover the parsers of bundles, STUN
responses, control packets, probes, the overlay message, port-mapping
replies and the remembered-device messages, the socket classifier and the
relay's forwarding decision; each ran for at least five minutes (3 to 89
million executions) without a crash. Test vectors pin every derivation and
message, and an independent Python checker that shares no code with the
implementation recomputes all hash, MAC and HKDF values from the
specification. The Android app (about 1{,}300 lines of Java) wraps the same Go
core with \texttt{gomobile} in the system's VPN service and adds pairing by
sharing a link to the app, one-tap reconnection to a remembered server, and
live speed and data-usage displays. When a session to a remembered server
ends without the user's asking, the app reconnects by itself, with pauses
growing to a minute, until it succeeds or the user disconnects; with the
exit, it holds a VPN interface that blocks all traffic meanwhile, so nothing
leaves around the tunnel. Each reconnection is a new session with fresh
post-quantum keys. For the exit, double-click scripts for
Windows and shell scripts for Linux and macOS install the program on a VPS
over SSH as a system service, pair over the same SSH session without the user
copying codes, and connect.

Starting WireGuard from a key exchange required care. Early tests delivered
the first packets 4--5\,s late on all desktop systems: both devices sent an
initiation at the same moment, so each answered the other's and discarded its
own state; $R$'s initiation reached $I$ before $I$'s WireGuard existed; and
Windows delayed a new adapter for duplicate-address detection. Now only $R$'s
WireGuard has a persistent keepalive, which makes wireguard-go initiate as
soon as the device is up; the multiplexer holds early WireGuard datagrams
until the device runs, with an atomic hand-over (a race found in CI); and $I$
holds its outgoing tunnel packets until it has answered $R$'s first
initiation, for at most 10\,s, and then enables its own keepalive. This
applies only to the first handshake: afterwards both sides are ordinary
WireGuard peers that rekey on their own, so one-directional traffic and
roaming behave as in plain WireGuard. Regression tests require the first
packet within 2\,s.

\section{Evaluation}
\label{sec:eval}

We ask: does \sys connect through the NATs that users have, and why not when
it does not (\S\ref{sec:nat-eval}, \S\ref{sec:order})? Does live rekeying stay
invisible to traffic (\S\ref{sec:rekey-eval})? What does it cost
(\S\ref{sec:cost})? Does the exit protect real devices against address and DNS
leaks (\S\ref{sec:exit-eval})? Do remembered devices behave as designed
(\S\ref{sec:remember-eval})?

\paragraph{Setup}
\emph{NAT laboratory.} Linux network namespaces give two hosts, each behind
one or two simulated routers, and an ``Internet'' core with two STUN servers,
a web server, a relay host and a what-is-my-address service, without outside
access. NAT types: \emph{none}; \emph{easy} (iptables \texttt{MASQUERADE}:
endpoint-independent mapping, address- and port-dependent filtering);
\emph{hard} (\texttt{MASQUERADE -{}-random-fully}: endpoint-dependent mapping);
\emph{cgnat}, an easy home router behind a carrier NAT that maps to another,
fixed port and filters, and \emph{cgnat-eif}, the same with
endpoint-independent filtering at the carrier NAT; and a \emph{+pmp} variant
with a PCP/NAT-PMP server on the router. Like typical home routers, each home
router drops unsolicited packets addressed to itself (a WAN firewall). The
laboratory runs on every commit in continuous integration (CI), and a checker
compares each cell with the outcome that NAT theory predicts.
\emph{CI platforms.} Linux, Windows and macOS, each on x86-64 and ARM64, with
real TUN interfaces and real exit-client routes.
\emph{Real deployment.} A Windows 10 PC on a home line behind its provider's
carrier-grade NAT and without IPv6; a Windows laptop, used on the same home
network and on a phone hotspot (mobile carrier NAT); an Android 13 phone on
mobile data; and an Ubuntu 24.04 VPS in a European data centre. Invites went through an ordinary
shared web-hosting account.

\paragraph{Why laboratory results carry over}
The laboratory's NATs are Linux netfilter, the NAT implementation inside many
home routers, configured for the mapping and filtering behaviours of
RFC~4787~\cite{rfc4787}; every laboratory finding below that concerns real
networks was first observed on a real network and then reproduced, and the
fixes were checked on the same real networks again.

\subsection{NAT Traversal}
\label{sec:nat-eval}

\begin{table}
  \caption{NAT laboratory: inviter's NAT, joiner's NAT and outcome. All cells
  match the prediction; ``direct'' means a direct UDP path with a post-quantum
  key and matching safety numbers.}
  \label{tab:nat}
  \small
  \begin{tabular}{@{}p{0.23\columnwidth}p{0.21\columnwidth}p{0.44\columnwidth}@{}}
    \toprule
    Inviter & Joiner & Outcome \\
    \midrule
    none & none & direct \\
    easy & easy & direct \\
    none & hard & direct (needs the triggered check) \\
    easy & hard & no path (exit code 5), as predicted \\
    hard & easy & no path, as predicted \\
    hard & hard & no path; ``both networks block direct connections'' \\
    hard+pmp & hard & direct, through the port mapping (also mirrored) \\
    hard & hard, relay & through the relay \\
    cgnat(-eif) & cgnat(-eif) & direct in all four combinations, reply pasted
      60\,s late \\
    \midrule
    easy, no WAN firewall & easy, no WAN firewall & no path
      (\S\ref{sec:nat-eval}) \\
    cgnat-eif, no WAN firewall & cgnat & no path (\S\ref{sec:order}); through
      the relay: connects \\
    \bottomrule
  \end{tabular}
\end{table}

Table~\ref{tab:nat} summarises the laboratory. Every cell matches its
prediction: two easy NATs connect, any combination of a hard NAT with an
address- and port-filtering NAT does not, and a public peer reaches a hard NAT
only thanks to the triggered check of \S\ref{sec:socket}, without which the
public side never received a probe reply and, as pump initiator, never started
round~0. A port mapping on either router, or the relay, connects two hard
NATs. The cells with two NATs per side and a reply pasted 60\,s after the
joiner started probing show that translated ports and a human-scale delay are
handled: one socket carries STUN and the probes, the invite and reply carry
the STUN-mapped port, and the joiner keeps probing until the inviter answers.

The laboratory also exposed an effect that shaped the design. Without the
routers' WAN firewall, even two easy NATs fail: the joiner's first probe
reaches the inviter's router before the inviter has sent anything, the router
accepts it into its own network stack, and its connection tracking confirms an
entry for that address and port pair. When the inviter then sends to the
joiner, the masquerading rule cannot reuse the port pair and picks another
port, so an ``easy'' NAT behaves like a symmetric one towards exactly this
peer.

\subsection{The Probe-Order Failure Mode}
\label{sec:order}

On the real networks, the home line (carrier-grade NAT) and the phone hotspot,
both of which STUN classified as easy, pairing failed twice with the home PC
as inviter: the inviter received no packet at all from the joiner. With the
roles swapped it connected and stayed up for nine minutes (558 encrypted
pings, post-quantum epochs 1 to 5, identical safety numbers). Pairing is
asymmetric in time: the joiner starts probing as soon as it has decoded the
invite, but the inviter sends only after a person pastes the reply,
typically minutes later. The laboratory reproduced the failure in exactly one
topology: an inviter whose carrier NAT forwards the early probes
(\emph{cgnat-eif}) to a home router without WAN filtering, which takes them
into its own stack. The router's entry for the joiner's flow then moves the
inviter's own packets to a different public port, which the joiner's
port-filtering NAT drops, while the joiner's probes keep landing in the
router's entry. The same networks connect with the roles swapped or with a
filtering carrier NAT. We observed this on one real network pair and make no
claim about its prevalence.

\paragraph{Mitigations studied}
\emph{Low-TTL early probes.} If the joiner's probes expire after its own NATs
but before the inviter's router, they open the joiner's mappings without
poisoning the inviter's. The reduced TTL applied to all of the joiner's
packets towards the inviter's public address, burst and slow phase alike,
until a reply arrived on that flow. Across eight laboratory topologies that vary the
number of routers on each side, and thirteen TTL settings plus none (112
cells; Table~\ref{tab:ttl} in the appendix), one rule fits every cell: a TTL
works exactly when it exceeds the hop number of the joiner's outermost NAT and
is below that of the device that mishandles the probes. TTL~7 covered all eight topologies, but failed on the
real networks, where only TTL~5 and~6 connected: the two access networks
belong to one operator, and the path was shorter than in any laboratory
topology. No fixed TTL is right everywhere, so we reverted it.
\emph{Inviter-first ordering.} With a signalling channel, the inviter sends
its first probe and only then signals the joiner to start; this connected the
failing order in 20 of 20 laboratory runs. An automatic retry in the opposite
order for the mirrored case connected only 7 of 20 runs and was not adopted.
\emph{What ships.} Static-file and text pairing have no signalling channel, so
a failed search in which nothing arrived suggests swapping the roles, and the
relay is the general fix: the failing real order connected through the
user's relay on the VPS (ping 4/4, about 112\,ms round trip through it), as
did the laboratory topology. Without a relay, two networks that \emph{both}
mishandle early probes cannot connect in either order with static-file or
text pairing. The lesson for NAT traversal designs is that
when signalling delays are human-scale, one side's early probes can change the
other side's NAT state; who probes first is part of the protocol.

\subsection{Live Rekeying}
\label{sec:rekey-eval}

In the laboratory a tunnel between two real kernel interfaces ran for
37.6\,minutes, with an operating-system ping through it every 2\,s during the
last 34 minutes: 19 post-quantum epochs (18 PSK switches) and 1012 of 1012
pings answered, so no key switch lost traffic. A packet
capture of a laboratory session that included a 100\,MB transfer contained
90{,}418 WireGuard, 282 control and 4 STUN packets and otherwise only link
housekeeping (ARP, IPv6 neighbour discovery and two ICMP port-unreachable
messages): nothing on the wire is plaintext. Nine scripted scenarios drive the
real state machines through every lost-message case and two consecutive
rounds. On real networks, rekeying ran across the two access networks above
(epochs 1--5), between the PC and the laptop on one LAN (epoch 4), through the relay
(epoch 2) and in every exit session below. In CI, WireGuard's handshake
completed 10, 11 and 12\,ms after both devices were up on Linux, Windows and
macOS, and the operating system's first ping crossed the tunnel after 31, 22
and 12\,ms.

\subsection{Costs}
\label{sec:cost}

\begin{table}
  \caption{Costs on an Intel Core i7-10870H (Windows 10 / Linux under WSL2).
  Throughput: median of three 4-second runs, 1400-byte packets, loopback,
  in-memory TUN.}
  \label{tab:cost}
  \small
  \begin{tabular}{@{}p{0.56\columnwidth}p{0.38\columnwidth}@{}}
    \toprule
    Measure & Value \\
    \midrule
    Pump round, both peers (AEAD, fragments included) & 0.46 / 0.49\,ms \\
    \quad X-Wing key gen., encaps., decaps., Windows & 110 / 156 / 123\,$\mu$s \\
    \quad the same, Linux & 112 / 155 / 137\,$\mu$s \\
    UDP payload per round (5 datagrams) & 2622\,B \\
    \quad with IPv4/UDP headers, one round per 120\,s & 23\,B/s, 2.0\,MB/day \\
    Idle session, all traffic, both directions\textsuperscript{a} & 390\,B/s, 34\,MB/day \\
    Invite file; text invite; reply code & 558\,B; 802 and 365 characters \\
    Throughput on our mux / default bind, Windows & 626 / 705\,Mbit/s \\
    Throughput on our mux / default bind, Linux & 2.73 / 1.87\,Gbit/s \\
    100\,MB over kernel TUN in namespaces (WSL2 / CI) & 1.3\,Gbit/s / 540\,Mbit/s \\
    \bottomrule
  \end{tabular}\\[2pt]
  \raggedright\footnotesize\textsuperscript{a}Computed from message sizes
  and timers, not measured: encrypted pings and answers, the pump, and
  WireGuard's keepalives and handshakes.
\end{table}

Table~\ref{tab:cost} lists the costs. A complete pump round, both peers
together, takes about half a millisecond of CPU time, dominated by the three
X-Wing operations; at one round every two minutes this is negligible. The
same numbers quantify the threat of \S\ref{sec:sas}: at 156\,$\mu$s per
encapsulation, an adversary could try the $10^6$ encapsulations needed to
grind a six-digit string in under three minutes on one core, and in seconds
on a small cluster, which is why the commitment is needed.

\paragraph{Idle traffic}
The pump adds about 2\,MB per day. It is not what dominates an idle session,
however: each side sends an encrypted ping every second (62 bytes on the
wire) and answers the other's (\S\ref{sec:socket}). Computed from the message
sizes and timers, an idle tunnel between two awake devices exchanges about
390\,B/s in both directions together, or 34\,MB per day, of which the pings
and their answers make up 92\,\%; WireGuard's keepalives and handshakes add
about 7\,B/s. While the peer is silent, for example a sleeping phone, pings
drop to one every 25\,s. The ping interval is the obvious setting to change
for metered links.

\paragraph{Throughput}
The shared socket costs 11\,\% of throughput against wireguard-go's default
bind on Windows. On Linux the multiplexer was 46\,\% \emph{faster}, but this
is an artefact of the harness, not a gain: the in-memory TUN delivers one
packet at a time, which disables the batching that the default bind combines
with batched kernel TUN reads and writes in a real deployment. We did not
measure the default bind over a kernel TUN, so the multiplexer's overhead
there is not quantified; over real kernel interfaces the multiplexer carried
100\,MB at 1.3\,Gbit/s, far above typical access links.

\subsection{Exit and Leak Tests}
\label{sec:exit-eval}

\begin{table}
  \caption{Exit tests. Real devices used the VPS as exit; leak tests used
  public test websites.}
  \label{tab:exit}
  \small
  \begin{tabular}{@{}p{0.27\columnwidth}p{0.66\columnwidth}@{}}
    \toprule
    Where & Result \\
    \midrule
    Windows 10 PC, home line & Public address: the VPS's. Extended DNS test,
      six rounds, before and after the policy rule was added: 8 and 9
      resolvers, all anycast nodes of the tunnel's resolver near the VPS; none
      of the access provider. The second session was a remembered device's
      reconnection, started from the setup scripts without codes \\
    Android 13 phone, mobile data & Public address: the VPS's; no IPv6 address;
      no \mbox{WebRTC} address; 18 resolvers, all of the tunnel's resolver; the session
      survives switching apps and turning the screen off briefly \\
    CI, six platforms & The OS's ping to an Internet address enters the tunnel;
      the pinned peer address keeps its path; on Windows the policy rule exists
      while connected; no route or rule is left after \\
    Laboratory & A what-is-my-address server sees the joiner's NAT address
      before, the exit's while connected and the NAT's again after; DNS goes
      through the tunnel; all routes, rules and forwarding settings are
      restored on both sides \\
    Laboratory, three devices & Three devices (two behind one NAT) use one exit
      at once, each in its own range; when one leaves, the others continue;
      nothing is left on the exit at the end \\
    \bottomrule
  \end{tabular}
\end{table}

Table~\ref{tab:exit} shows that the exit hides the client's address and
resolver on both real devices. On Windows we repeated the leak test after
adding the Name Resolution Policy Table rule, because resolution across
physical and virtual adapters on a real home network may differ from a CI
runner; neither test, with or without the rule, found a resolver of the
access provider, and CI checks that the rule exists while connected and is
gone afterwards. The exit server's setup script, which installs the
program as a system service, was also run end to end from a Windows PC to the
VPS. A regression test plays the on-path adversary of \S\ref{sec:security}: in
a running exit session it rewrites the source address of one authenticated
packet from the exit to a foreign address, and the client keeps both its pin
and its endpoint (before the fix it pinned the foreign address).

\subsection{Remembered Devices}
\label{sec:remember-eval}

In the laboratory a device pairs once with a server, both opting in; the
server runs the listener with the exit offered; the device then reconnects
twice without codes, seeing the exit's address each time, while the stored
key changes on each reconnection. A copy of the device's first record, tried
after the second reconnection, gets no answer, and the server reports it, as
\S\ref{sec:remember} predicts. On the real VPS, the Android app reconnected
with one tap. With only one side opting in, nothing is stored. Regression
tests reproduce the two lockouts of \S\ref{sec:security}: in one, the
reconnecting client is the pump responder and everything it sends after its
epoch-1 install is lost, so the server never derives the new key; in the
other, a copy of the older record reconnects first. In both, the device's
next reconnection succeeds; with the earlier key handling, both tests fail.
Another test checks that successive \msg{RESUME}s share no 16-byte field.

\subsection{Lessons From Deployment}
\label{sec:lessons}

Three observations from real devices may help other designers. (1) On Android,
another app configured as the always-on VPN makes the system reject any other
VPN app's consent request without showing a dialog (it closed after about
0.27\,s); since only one app can be the prepared VPN
service~\cite{androidvpn}, our app now detects the instant refusal and points
to the setting. (2) Messengers wrap long codes in formatting characters; codes
must be found inside arbitrary surrounding text. (3) Phones sleep, and
liveness must be asymmetric. Our first version ended every session that
stayed silent for 60\,s, so an idle phone lost its tunnel after a minute.
Tolerating silence on both sides fixed that but, on the real phone, left a
dead session ``connected'' after the user closed the SSH window in which the
server had paired: the phone kept sending and received nothing. Now only the
inviter tolerates silence, the joiner counts only time it ran, a closed
terminal ends the inviter's session cleanly, and the app reconnects by
itself (\S\ref{sec:socket}); on the same phone, the tunnel now comes back
through the server's service after the SSH window is closed. Tests reproduce
both failures: with the default
timers scaled down by 300, a sleeping joiner (its event loop stopped for the
equivalent of 7.5\,minutes) keeps its session, and a joiner whose inviter
fell silent ends within the scaled minute.

\section{Related Work}
\label{sec:related}

\begin{table*}
  \caption{Comparison with deployed approaches. ``Third party'' is a party
  that must be trusted with keys, the device graph or traffic.}
  \label{tab:compare}
  \small
  \begin{tabular}{@{}p{0.16\textwidth}p{0.14\textwidth}p{0.09\textwidth}p{0.19\textwidth}p{0.12\textwidth}p{0.16\textwidth}@{}}
    \toprule
    System & Post-quantum key & Refreshed & Third party & NAT traversal & Pairing \\
    \midrule
    Commercial PQ VPNs~\cite{mullvad2025pq, nordvpn2024pq, expressvpn2025pq}
      & ML-KEM (some with McEliece) into the PSK & per connection
      & provider: destinations, address, payment identity & not needed
      (client--server) & account and app \\
    Tailscale~\cite{tailscale2020works}, Headscale~\cite{headscale}
      & not documented & --- & coordination server: devices, keys, endpoints;
      key signing optional~\cite{tailnetlock} & yes, with relays & identity
      provider login \\
    NetBird~\cite{netbirdha} & Rosenpass, optional, deprecated~\cite{netbirdpq}
      & 2\,min & management and signal servers & yes (ICE), relay & login or
      setup key \\
    WireGuard + Rosenpass~\cite{rosenpass} & Classic McEliece and Kyber & 2\,min
      & none & no; separate port & manual exchange of static keys and
      endpoints \\
    Algo~\cite{algo}, Outline~\cite{outline} & no & --- & the user's server
      & not needed (client--server) & the administrator distributes keys \\
    \sys & X-Wing, from the first data packet & 2\,min, same socket & none
      (optional own relay or exit) & yes, same socket; own relay & 558-byte
      encrypted file or code, safety number \\
    \bottomrule
  \end{tabular}
\end{table*}

\paragraph{Post-quantum WireGuard}
Post-quantum WireGuard~\cite{huelsing2021pqwg} replaces the handshake by KEMs
and was verified in Tamarin; Lafourcade et al.\ found weaknesses in the
original design and proposed a hybrid variant~\cite{lafourcade2025wireguard},
and Hashimoto et al.\ revisited its security with reinforced
KEMs~\cite{hashimoto2026revisiting}. Rosenpass~\cite{rosenpass} instead runs a
separate post-quantum handshake, authenticated with static Classic McEliece
keys whose public part is about half a megabyte, and hands the result to
WireGuard as its PSK every two minutes; it comes with a symbolic ProVerif
analysis. \sys follows Rosenpass in using the PSK slot, the two-minute period,
initiator-only retransmission and a key timeout, but differs in what the
exchange depends on: it authenticates with a symmetric chain rooted in a
pairing secret rather than with pre-distributed static keys, and it runs in
the tunnel's own socket, so it inherits NAT traversal and relaying instead of
requiring a reachable second port. Beyond VPNs, hybrid post-quantum key
exchange was tested in TLS early~\cite{alkim2016newhope}, KEM-based
authentication was proposed for TLS and Noise~\cite{schwabe2020kemtls,
angel2022pqnoise}, PQXDH was formally verified for
messaging~\cite{bhargavan2024pqxdh}, and IKEv2 can mix post-quantum PSKs and
additional key exchanges~\cite{rfc8784, rfc9370}.

\paragraph{Commercial and mesh VPNs}
Mullvad first establishes a classical WireGuard tunnel, runs a post-quantum
KEM exchange inside it and reconnects with the result as PSK, by default on
desktop since 2025~\cite{mullvad2025pq}; NordVPN and ExpressVPN place ML-KEM
secrets in the PSK slot~\cite{nordvpn2024pq, expressvpn2025pq}, and Proton
VPN has announced the groundwork~\cite{protonroadmap}. All negotiate with the
provider. Mesh VPNs such as Tailscale, its self-hosted control server
Headscale, NetBird, ZeroTier and Nebula~\cite{tailscale2020works, headscale,
netbirdha, zerotier, nebula} connect devices directly but rely on coordination,
signalling or discovery servers. Tailnet Lock lets users sign node keys so a
compromised coordinator cannot add devices~\cite{tailnetlock}; key
transparency~\cite{melara2015coniks} is another way to constrain a key
server. Neither removes the server's view of devices and endpoints. Self-hosted
VPN servers such as Algo and Outline~\cite{algo, outline} remove the provider
but are client--server, classical, and need an administrator to distribute
keys. Table~\ref{tab:compare} summarises the comparison.

\paragraph{Pairing and authentication strings}
Magic Wormhole~\cite{wormhole} pairs two computers through a short code and a
PAKE~\cite{abdalla2005spake} relayed by an online mailbox server. \sys uses a
long secret in a link instead, which needs no online server and works through
static storage, at the price of a longer code. Commit-then-reveal for short
authentication strings goes back to SAS-based key
agreement~\cite{vaudenay2005sas, pasini2006sas} and ZRTP~\cite{rfc6189};
studies of key-fingerprint comparison inform how such numbers should be
shown~\cite{dechand2016fingerprints, tan2017unicorns, unger2015sok}.

\paragraph{NAT traversal and VPN measurement}
Hole punching~\cite{ford2005p2p, rfc5128} and its success rates in the
wild~\cite{halkes2011puncturing} are well studied, as is the spread of
carrier-grade NAT~\cite{richter2016cgnat}; we are not aware of a prior
description of the probe-order effect of \S\ref{sec:order}, but we do not
claim its mechanism is new. VPN clients and providers have been measured for
leaks, interception and misleading claims~\cite{perta2015glance,
ikram2016android, khan2018vpn, ramesh2022vpnalyzer}, attacked through routing
tables~\cite{xue2023bypassing} and connection inference~\cite{tolley2021blind},
and studied from the users' side~\cite{namara2020vpn, dutkowska2022vpn,
binkhorst2022vpn}; that work motivates our leak protection and our focus on
whom a VPN asks its users to trust.

\section{Limitations and Discussion}
\label{sec:limits}

\paragraph{No formal analysis or audit}
Our security arguments are informal. The key schedule, the pump's install
discipline and the commit--reveal argument should be modelled in a tool such
as Tamarin or ProVerif, as has been done for related
protocols~\cite{huelsing2021pqwg, lafourcade2025wireguard, rosenpass}; the use
of the HPKE exporter for the pump secret, of the chain key directly as an
HKDF-Expand key, and of HKDF as a dual PRF deserve review. Neither the
protocol nor the code has been audited, and both were written with
substantial AI assistance (see the AI Use section), reviewed by the authors.

\paragraph{Issues found while preparing this paper}
The issues found while preparing this paper are fixed in the evaluated
version, each with a regression test that fails without its fix: the exit
client's pin followed unannounced addresses (\S\ref{sec:security}); a
remembered device could be locked out by a lost packet or by a copy of its
record, and its reconnections carried a fixed identifier
(\S\ref{sec:security}); the reconnect messages were not fuzzed
(\S\ref{sec:impl}); and sessions to sleeping phones ended after 60\,s, while
the first fix of that kept a dead session when the server's terminal was
closed (\S\ref{sec:lessons}). None remains open.

\paragraph{Reachability}
Static-file and text pairing have no signalling channel, so they cannot
enforce the inviter-first order of \S\ref{sec:order}. Without a relay, two
networks that both take early probes into their routers' own stacks cannot
connect, and networks that block UDP are not supported.

\paragraph{No user study}
We designed for non-experts and tested with the authors' own devices, but we
have not studied whether non-experts can pair, compare safety numbers or set
up an exit, nor validated the benefit for any user population, such as
people who distrust VPN providers. These claims are untested.

\paragraph{Scope of the measurements}
The probe-order failure was observed on one real network pair; its
prevalence is unknown. Our real-device tests cover Windows 10 and Android 13
and one VPS; Linux and macOS clients were tested in CI and the laboratory
only. Throughput was measured on one machine.

\paragraph{Mobile devices}
A session survives its phone's sleep up to the post-quantum key's maximum
age of 30\,minutes; after a longer sleep, or when the server's session ended,
the app reconnects by itself, but only to a remembered server, so a one-time
pairing still needs a new invite. While both devices are awake,
the once-per-second encrypted ping dominates the data volume
(\S\ref{sec:cost}); a longer interval would suit metered links and battery
life.

\paragraph{Remaining trust and coverage}
The messenger that carries the link is the trust anchor of a pairing: the
safety number detects an active attack only if the users compare it, and
anyone who can read the messenger's messages learns both devices' addresses
without being detected. The default STUN servers of large providers learn
devices' addresses (other servers can be configured, or STUN disabled). The
provider that hosts the user's relay or exit can observe its traffic. IPv6 is
not yet carried inside the tunnel, the macOS client does not set DNS, and each
pairing connects exactly two devices.

\section{Conclusion}
\label{sec:conclusion}

A personal VPN does not need a provider or a coordination server to be
post-quantum and to work through NATs. \sys pairs devices through an
encrypted file on any web space, keeps the post-quantum exchange in the
tunnel's own socket so that it follows every path NAT traversal or a relay
finds, starts WireGuard only with a post-quantum key, and fails closed. It
costs half a millisecond and 2.6\,kB every two minutes. The hard part was not
the cryptography but the network: who probes first can decide whether two
devices meet at all.


\appendix

\begin{ethics}
This work involved no human subjects and no data about people other than the
authors. All experiments ran on the authors' own devices, home networks, mobile
subscriptions and rented server, and in simulated networks without outside
access; the leak tests used public test websites as intended. The exit
feature carries only the traffic of the devices that the user pairs with it,
requires explicit consent on both sides, and shows a warning about the legal
responsibility of operating an exit. We found no vulnerability in third-party
products that would require disclosure; the NAT behaviour of
\S\ref{sec:order} is a consequence of standard router configurations rather
than a flaw of a particular product. Because no human subjects or personal
data of others were involved, the work was not submitted to an ethics review
board.
\end{ethics}

\begin{openscience}
We provide an anonymised artifact with the complete source code, tests, test
vectors, the independent vector checker, the NAT laboratory scripts and the
protocol and threat-model documents, with build and test instructions:
\url{https://zenodo.org/records/24629721?preview=1&token=eyJhbGciOiJIUzUxMiJ9.eyJpZCI6IjM4ZTJmMzg2LTJkYjctNDE2NS1hZmYyLTMyOTdiOTBmY2M3YSIsImRhdGEiOnt9LCJyYW5kb20iOiIwY2Y1NDQ2ZGVlMTY5ODJjZDUyOWJjNDMyMjQ4NTE4ZCJ9.5qj3USyGQzca3kirlVYStZwZC6nE2AfZ4abAf99urFNt6xhbFeqKQbfdUmJYGW3iqvW_h3aLOire-kbbe6JdSA}.
The system's name, the repository location and the authors' identities are
replaced, and the protocol labels carry the anonymised name, so the test
vectors were regenerated in the artifact. Records of the authors' tests on
real devices are summarised in the paper rather than included, because they
identify people and places. Upon acceptance, we will release the code under
the MIT license.
\end{openscience}

\begin{ai}
AI-based tools (Claude Code) were used under the authors' direction to assist with implementation, testing, and drafting of this paper (including the figures), and for a pre-submission review. The authors set the design brief, made every design decision, ran all tests on real devices, verified every change against the code and specification, and take full responsibility for the accuracy, originality, and integrity of all content.
\end{ai}

\bibliographystyle{ACM-Reference-Format}
\bibliography{refs}

\section{Protocol Summary}
\label{app:protocol}

\begin{table}[h]
  \caption{Messages on the shared UDP socket: key epoch, body size and UDP
  payload on the wire.}
  \label{tab:messages}
  \small
  \begin{tabular}{@{}llll@{}}
    \toprule
    Message & Epoch & Body & On the wire \\
    \midrule
    \msg{PROBE} / \msg{PROBE\_REPLY} & cur. & 9 / 27\,B & 37 / 55\,B \\
    \msg{PUMP\_PK} (2 fragments) & $n$ & 1248\,B & 1200 + 116\,B \\
    \msg{PUMP\_CT} (1 fragment) & $n$ & 1152\,B & 1186\,B \\
    \msg{PUMP\_ACK} & $n+1$ & 64\,B & 92\,B \\
    \msg{PUMP\_DONE} & $n+1$ & 0\,B & 28\,B \\
    \msg{PING} / \msg{PONG} & cur. & 18--1042\,B & 46--1070\,B \\
    \msg{CLOSE} & cur. & 1\,B & 29\,B \\
    \msg{OVERLAY} & cur. & 8\,B & 36\,B \\
    Relay \msg{BIND} / \msg{BOUND} & --- & --- & 43 / 2\,B \\
    \msg{RESUME} / \msg{RESUMED} & --- & --- & 99 / 101\,B \\
    \bottomrule
  \end{tabular}
\end{table}

Control packets add a 12-byte header and a 16-byte tag to the body;
\msg{PUMP\_PK} and \msg{PUMP\_CT} also carry a 6-byte fragment header per
datagram (a 32-bit message identifier, the fragment index and the fragment
count), and \msg{PUMP\_PK}'s body is split into 1166 and 82 bytes. The
default \msg{PING} carries 16 bytes of data (62 bytes on the wire). Relay
messages are not encrypted (they carry only the session identifier, the ticket
and the role).

\paragraph{Remembered-device messages}
With $\mathit{prk}_K = \Ext(\lbl{resume}, K)$ and
$\mathsf{AEAD}_{k}(\mathit{nonce}; \mathit{ad}; \mathit{pt})$ denoting
XChaCha20-Poly1305,
\begin{align*}
  k_r &= \Exp(\mathit{prk}_K, \lbl{resume aead}),\\
  \mathit{tag} &= \Exp(\mathit{prk}_K, \lbl{resume tag}, 16),\\
  \msg{RESUME}  &= h_c \cat \mathsf{AEAD}_{k_r}(\nu_c;\, h_c;\, t \cat w_c \cat f),\\
  h_c &= \mathit{type} \cat \mathit{tag} \cat \nu_c,\\
  \msg{RESUMED} &= h_s \cat \mathsf{AEAD}_{k_r}(\nu_s;\, h_s;\, w_s \cat \mathit{port} \cat f),\\
  h_s &= \mathit{type} \cat \nu_c \cat \nu_s,
\end{align*}
where \textit{type} is two bytes (message type and operation), the nonces
24 random bytes each, $t$ the client's clock in seconds (8 bytes), $w_c$ and
$w_s$ 32-byte WireGuard public keys, \textit{port} 2 bytes and $f$ a flags
byte that must be zero. The headers are the associated data, so the tag,
both nonces and, through $h_s$, the binding of the answer to its request are
authenticated; random nonces let both directions share $k_r$. $K$ thus has
four uses, each separated by its own HKDF label or position: the source of
$k_r$ and of the tag, the input keying material of the resumed $psk_0$, and
the salt of the key update. The record's identifier never appears on the
wire.

Constants: invite lifetime 600\,s by default (at most 3600\,s), clock-skew
tolerance $\pm 120$\,s, at most eight candidates, probe burst every 150\,ms for
15\,s then every 2\,s, path settling 300\,ms, pump interval $120 \pm 10$\,s,
pump retransmission 1, 2, 4, 8\,s then every 8\,s, previous-epoch grace 30\,s,
round-0 deadline 30\,s, refresh warning after 10\,min, teardown after
30\,min, keepalive 25\,s, replay window 2048 packets. The full specification,
including test vectors, is part of the artifact.

\section{TTL Study}
\label{app:ttl}

\begin{table}[h]
  \caption{TTLs of the joiner's early probes with which pairing connected in
  the failing order (\S\ref{sec:order}), reply pasted 20\,s after the joiner
  started; TTLs 2--14 tested. Without a fix, only the healthy inviter
  connects.}
  \label{tab:ttl}
  \small
  \begin{tabular}{@{}p{0.34\columnwidth}cp{0.34\columnwidth}@{}}
    \toprule
    Topology & $(r_1, r_2, r_3, r_4)$ & Working TTLs \\
    \midrule
    T1-like & 2, 2, 2, 1 & 5--11 \\
    shallow joiner & 0, 2, 2, 1 & 3--9 \\
    deep joiner & 4, 2, 2, 1 & 7--13 \\
    short path & 2, 0, 0, 1 & 5--7 \\
    long path & 2, 4, 4, 1 & 5--14 (and above) \\
    deep inviter & 2, 2, 2, 3 & 5--13 \\
    carrier accepts probes & 2, 2, 2, 1 & 5--9 \\
    healthy inviter & 4, 2, 2, 1 & 7--14 (and above) \\
    \midrule
    Real networks & unknown & 5 and 6; 7 fails (5--7 tried) \\
    \bottomrule
  \end{tabular}
\end{table}

\paragraph{Topology}
Hops are counted from the joiner, whose home router is hop~1. Next come $r_1$
access routers, the joiner's carrier NAT at hop $r_1 + 2$, $r_2$ routers of
the joiner's provider, the laboratory's one-hop core, $r_3$ routers of the
inviter's provider, the inviter's carrier NAT at hop $r_1 + r_2 + r_3 + 4$,
$r_4$ access routers, and the inviter's home router at hop
$r_1 + r_2 + r_3 + r_4 + 5$. The joiner is always behind \emph{cgnat}
(\S\ref{sec:eval}). In the first six rows the inviter is behind
\emph{cgnat-eif} and its home router has no WAN firewall, so it takes the
early probes into its own stack. In ``carrier accepts probes'' both sides are
behind \emph{cgnat} with normal home routers, and the inviter's carrier NAT
itself takes the probes. The ``healthy inviter'' is the deep-joiner network
with the inviter's home router keeping its WAN firewall, so nothing
mishandles the probes.

\paragraph{Rule}
A probe sent with TTL $t$ is forwarded by the devices at hops below $t$ and
can be delivered to the device at hop $t$. It must be forwarded by the
joiner's outermost NAT, at hop $m = r_1 + 2$, and must not reach the
mishandling device, at hop $k$, so a TTL works exactly when
$m + 1 \le t \le k - 1$: from $r_1 + 3$ up to $r_1 + r_2 + r_3 + r_4 + 4$ in
the first six rows, $r_1 + r_2 + r_3 + 3$ when the carrier NAT accepts the
probes, and without an upper bound for the healthy inviter. Every cell of the
study matches this rule. In the healthy-inviter topology, which connects
without any fix, TTLs below 7 break the pairing: a TTL low enough for short
paths fails for joiners whose outermost NAT is far away, and one high enough
for those fails on short paths such as the real one.

\section{Design Alternatives}
\label{sec:alternatives}

\paragraph{Why not a PAKE?}
A password-authenticated key exchange would allow short codes, as in Magic
Wormhole~\cite{wormhole}, but a short code is safe only while an online party
limits guesses, which brings back a server; static storage cannot rate-limit.
A 32-byte secret in a link or code needs no such party, and messengers make
long links cheap to send.

\paragraph{Why symmetric authentication for the pump?}
Rosenpass authenticates every exchange with static post-quantum keys that
must be distributed beforehand~\cite{rosenpass}. In \sys the pairing secret
already authenticates the two devices against a quantum adversary, and the
chain of keys carries that authentication forward, so each round needs only
an ephemeral KEM key pair. The price is that an adversary who steals a current
chain key can stay in the middle of later rounds (\S\ref{sec:security}).

\paragraph{Why one socket?}
A separate key-exchange port needs its own mapping on every NAT on the path,
which doubles the work and the failure modes of hole punching and requires a
relay to carry a second flow. Sharing the socket makes the key exchange follow
exactly the path that WireGuard uses, including relays and roaming.

\paragraph{Why four messages?}
With three messages, $R$ would have to retransmit too, and if the last message
were lost $R$ could install the key through an implicit acknowledgement yet
never learn the revealed nonce, so the two devices could show different safety
numbers. The fourth message, 28 bytes every two minutes, gives one
retransmitter and the same number on both sides.

\paragraph{Why unmodified WireGuard?}
Its handshake and data plane are analysed and widely deployed, and using only
its PSK slot keeps \sys at least as secure as plain WireGuard if the
post-quantum part fails. It also lets the data plane move to a kernel
implementation without protocol changes.

\end{document}